\documentclass[12pt]{article}

\usepackage[margin=1in]{geometry}
\usepackage{setspace}
\usepackage{amsmath,amssymb,amsthm}
\DeclareMathOperator*{\supp}{supp}

\newtheoremstyle{break}
  {\topsep}{\topsep}
  {\itshape}{}
  {\bfseries}{}
  {\newline}{}
\theoremstyle{break}
\newtheorem{exmp}{Example}
\newtheorem{theorem}{Theorem}

\usepackage{xcolor}
\usepackage{sectsty}
\sectionfont{\color{teal}}
\definecolor{myblue}{rgb}{0.05,0.35,0.9}

\usepackage[longnamesfirst]{natbib}
\usepackage[colorlinks=true,hyperfootnotes=false,
            linkcolor=myblue,citecolor=myblue,urlcolor=myblue]{hyperref}

\begin{document}
\title{A Lexicographic Characterization of Admissibility\footnote{I thank Qingmin Liu for generously suggesting the proof strategy used to establish Theorem \ref{thm_finite}, and Ian Ball, Tilman Börgers, Elliot Lipnowski, George Mailath, and Juuso Toikka for helpful discussions. The views expressed here do not in any way represent the views of the U.S. Naval Academy, U.S. Navy, or the Department of Defense.}}

\author{Ashwin Kambhampati\thanks{
	Department of Economics, United States Naval Academy. Email: {\tt kambhamp@usna.edu}.}}
\date{\today}
\maketitle

\begin{abstract}
Let $X$ be a nonempty convex set of decisions, $\Theta$ be a nonempty finite set of states, and $u:X \times \Theta \rightarrow \mathbb{R}$ be a payoff function that is affine in its first argument. An admissible decision need not be a best-response to any single full support belief. This note shows, however, that a decision is admissible if and only if it maximizes lexicographic expected utility with respect to a full support lexicographic probability system with at most $|\Theta|$ beliefs.
\end{abstract}

\section{Setup}

Let $X$ be a nonempty convex set of decisions, $\Theta$ be a nonempty finite set of states, and $u:X \times \Theta \rightarrow \mathbb{R}$ be a payoff function that is affine in its first argument. A decision $x \in X$ is \textbf{admissible} if there does not exist another decision $ \hat x \in X$ such that
\[u(\hat x,\theta) \geq u(x, \theta) \quad \text{for all $\theta \in \Theta$}\]
and there exists a $\hat \theta \in \Theta$ for which
\[u(\hat x,\hat \theta) > u( x, \hat \theta).\] 

Admissibility will be characterized as optimality with respect to a full support lexicographic probability system. A \textbf{lexicographic probability system (LPS)} is a finite sequence of probability measures (beliefs) over $\Theta$ denoted by $\mu=(\mu_1, \ldots, \mu_K)$ for some integer $K \geq 1$. An LPS of length $K$ has \textbf{full support} if
\[ \bigcup^K_{k=1} \supp(\mu_k)= \Theta, \]
or, equivalently, for all $\theta \in \Theta$, there exists an integer $k \in \{1, \ldots, K\}$ for which $\mu_k(\theta)>0$. For $a,b \in \mathbb{R}^K$, write $a \geq_L b$ if, for every
		$k \in \{1,\ldots,K\}$ such that $b_k > a_k$, there exists some
		$j < k$ such that $a_j > b_j$. A decision $x \in X$ is (lexicographically) optimal with respect to an LPS $\mu$, or \textbf{$\mu$-optimal}, if, for all $\hat x \in X$,
\[ \left( \sum_{\theta \in \Theta} \mu_k(\theta) u(x,\theta) \right)^K_{k=1} \geq_L \left( \sum_{\theta \in \Theta} \mu_k(\theta) u(\hat x,\theta) \right)^K_{k=1}. \]

\section{Characterization}

The following example illustrates that an admissible decision need not be a best response to any full support probability measure (belief) over $\Theta$. Nevertheless, it is possible to construct a full support LPS against which it is optimal.

\begin{exmp}[Adapted from Example 2 of \cite{chengborgers_2025}]\label{ex_nobelief}
Let $X=\Delta(A)$ be the set of Borel probability measures on a set of actions $A:=[0,1]$ and let $\Theta= \{0,1\}$ be a set of states. Define $u:X \times \Theta \rightarrow \mathbb{R}$ by
\[u(x,\theta)= - \int_{A} (a-\theta)^2 dx(a). \] For any measurable space $M$, let $\delta_m$ denote the Dirac measure at $m \in M$. The decision $x=\delta_0$ is admissible because it is the unique best response at $\theta=0$. However, it is not a best response to any belief $\nu \in \Delta(\Theta)$ with $\nu(0) \in (0,1)$ (the unique best response to such a belief is $x=\delta_{1-\nu(0)}$). On the other hand, $x=\delta_0$ is $\mu$-optimal with respect to the full support LPS $\mu=(\delta_0, \delta_1)$.
\end{exmp}

 The following result establishes that a decision is admissible if and only if it is optimal with respect to a full support LPS that has at most $|\Theta|$ beliefs.

\begin{theorem}\label{thm_finite}
A decision $x \in X$ is admissible if and only if there exists a full support LPS $\mu=(\mu_1, \ldots, \mu_K)$ satisfying $K \leq |\Theta|$ against which it is $\mu$-optimal.
\end{theorem}

\begin{proof}
($\Leftarrow$) Sufficiency is proven via the contrapositive statement. Suppose $x \in X$ is inadmissible. Then, there exists a decision $\hat x \in X$ for which \[u(\hat x,\theta) \geq u(x, \theta) \quad \text{for all $\theta \in \Theta$}\]
and a state $\hat \theta \in \Theta$ for which
\[u(\hat x,\hat \theta) > u( x, \hat \theta).\] For any full support LPS $\mu=(\mu_1, \ldots, \mu_K)$, there exists a smallest $J \in \{1, \ldots, K\}$ satisfying $\mu_J(\hat \theta)>0$. It follows that, for any $j \leq J$, \[\sum_{\theta \in \Theta} \mu_j(\theta) u(\hat x,\theta) \geq \sum_{\theta \in \Theta} \mu_j(\theta) u(x,\theta)\] and 
\[\sum_{\theta \in \Theta} \mu_J(\theta) u(\hat x,\theta) > \sum_{\theta \in \Theta} \mu_J(\theta) u(x,\theta).\] Hence, $x$ cannot be $\mu$-optimal.

($\Rightarrow$) To prove necessity, suppose $x$ is admissible. A full support LPS $\mu=(\mu_1, \ldots, \mu_K)$ against which $x$ is $\mu$-optimal is constructed inductively.

\paragraph{Base case.} For each $\hat x \in X$, define the vector of payoff differences relative to $x$,
\[ d(\hat x):= (u(\hat x, \theta)-u(x,\theta))_{\theta \in \Theta}. \] Then, the set of all such differences is
\[D:=\{d(\hat x): \hat x \in X\}.\] A decision $\hat x$ dominates $x$ if and only if its payoff difference vector $d(\hat x)$ is an element of
\[B:= \mathbb{R}^{|\Theta|}_+ \backslash \{\mathbf{0}\},\] where $\mathbf{0}$ is the zero vector of length $|\Theta|$. Because $X$ is convex and payoffs are affine in decisions, $D$ is convex. Moreover, by admissibility,
\[D \cap B= \emptyset.\]
Thus, $D$ and $B$ are nonempty convex subsets of $\mathbb{R}^{|\Theta|}$ with disjoint relative interiors (the relative interior of a set is contained in the set). From the proper separating hyperplane theorem (e.g., Theorem 7.35 of \cite{aliprantis2006infinite}), it follows that there is a vector $q \in \mathbb{R}^{|\Theta|}$ such that, for all $d \in D$ and $b \in B$,
\[q \cdot d \leq q \cdot b \]
and, for some $\hat d \in D$ and $\hat b \in B$,
\[q \cdot \hat d < q \cdot \hat b.\] Because $\mathbf{0} \in D$, $q \cdot b \geq 0$ for every $b \in B$. For each $\theta \in \Theta$, taking $b$ to be the vector with one at state $\theta$ and zero elsewhere establishes $q_\theta \geq 0$. By the strict inequality for $\hat d$ and $\hat b$, it follows that $q \neq \mathbf{0}$, i.e., $q_\theta>0$ for some $\theta \in \Theta$. The equation
\[\mu_1(\theta)= \frac{q_\theta}{\sum_{ \theta' \in \Theta} q_{\theta'}} \] thus defines a probability measure on $\Theta$. Because $b \in B$ can be taken arbitrarily close to $\mathbf{0}$, $q \cdot d \leq 0$. It follows that $\mu_1 \cdot d \leq 0$ for all $d \in D$. Equivalently, $x$ is $\mu$-optimal with respect to $\mu=(\mu_1)$.

\paragraph{Inductive step.} Suppose that $x$ is $(\mu_1, \ldots, \mu_k)$-optimal, where $k \geq 1$. Let the set of states that have thus far received zero probability be denoted by \[\Theta_k := \{\theta \in \Theta: \mu_j(\theta)=0~ \text{for all $j=1, \ldots, k$}\}.\] 
If $\Theta_k=\emptyset$, stop the construction and set $K=k$. The LPS $\mu=(\mu_1, \ldots, \mu_K)$ has full support by the definition of $\Theta_k$ and $x$ is $\mu$-optimal by the induction hypothesis. If $\Theta_k \neq \emptyset$, define the set of payoff differences corresponding to decisions that yield the same payoff as $x$ at each belief,
\[D_k := \{d \in D: \mu_j \cdot d=0 ~ \text{for all $j \leq k$}\}, \]
and the set of dominating vectors that are zero for states outside of $\Theta_k$,
\[B_k := \{b \in B: b_\theta=0~ \text{for all $\theta \in \Theta \backslash \Theta_k$} \}. \] As in the base case, $D_k$ and $B_k$ are nonempty, disjoint convex sets. Proper separation then again yields a vector $q \in \mathbb{R}^{|\Theta|}$ such that, for all $d \in D_k$ and $b \in B_k$,
\[q \cdot d \leq q \cdot b\]
and, for some $\hat d \in D_k$ and $\hat b \in B_k$,
\[ q \cdot \hat d < q \cdot \hat b. \]
Because $\mathbf{0} \in D_k$, $q \cdot b \geq 0$ for every $b \in B_k$. For each $\theta \in \Theta_k$, taking $b$ to be the vector with one at state $\theta$ and zero elsewhere establishes $q_\theta \geq 0$. Now, define a vector $p \in \mathbb{R}^{|\Theta|}$ by
\[p_\theta= q_\theta+c \left( \sum^k_{j=1} \mu_j(\theta) \right),\]
where $c>0$ is chosen sufficiently large so that $p_\theta>0$ for all $\theta \in \Theta \backslash \Theta_k$. Because $p_\theta=q_\theta \geq 0$ for $\theta \in \Theta_k$, it follows that the equation
\[\mu_{k+1}(\theta)=\frac{p_\theta}{\sum_{\theta' \in \Theta} p_{\theta'}}\] defines a probability measure on $\Theta$. Because $b \in B_k$ can be taken arbitrarily close to $\mathbf{0}$, $q \cdot d \leq 0$. Hence, for any $d \in D_k$,
\[ \mu_{k+1} \cdot d= \frac{1}{\sum_{\theta' \in \Theta} p_{\theta'}} \left( q \cdot d \right) \leq 0. \] By the induction hypothesis, it follows that $x$ is $(\mu_1, \ldots, \mu_{k+1})$-optimal.

\paragraph{Induction terminates with $K \leq |\Theta|$.} In the process of constructing the $(k+1)$-th belief, proper separation produces vectors $\hat b \in B_k$ and $\hat d \in D_k$ satisfying $q \cdot \hat d < q \cdot \hat b$. Set $z= \hat b - \hat d$.  By the definitions of $B_k$ and $D_k$, it follows that 
\[ \mu_j \cdot z =0 \qquad \text{for all $j \leq k$}.\]
Then,
\[\mu_{k+1} \cdot z = \frac{q \cdot z + c \sum^k_{j=1} \mu_j \cdot z}{\sum_{\theta'}p_{\theta'}}= \frac{q \cdot z}{\sum_{\theta'} p_{\theta'}} >0,\] where $q \cdot z>0$ is from $q \cdot \hat d < q \cdot \hat b$. Now, observe that $\mu_{k+1}$ is not an element of the span of the vectors $\mu_1, \ldots, \mu_k$. If it were, then $\mu_{k+1}=\sum^k_{j=1} a_j \mu_j$ for some coefficients $a_1, \ldots, a_k \in \mathbb{R}$. But then, $\mu_{k+1} \cdot z= \sum^k_{j=1} a_j (\mu_j \cdot z)=0$, a contradiction. The vectors $\mu_1, \ldots, \mu_k, \mu_{k+1}$ are thus linearly independent (see, e.g., Lemma 2.19 of \cite{Axler2024}). 

From the previous paragraph, the $k$ beliefs that have already been constructed ($\mu_1, \ldots, \mu_k$) are linearly independent and, by the definition of $\Theta_k$, lie in the subspace
\[ S_k:=\{x \in \mathbb{R}^{|\Theta|}: x_\theta =0 ~ \text{for all $\theta \in \Theta_k$}\} \subseteq \mathbb{R}^{|\Theta|}.\]
By Theorem 2.32 of \cite{Axler2024}, $\mu_1, \ldots, \mu_k$ are therefore contained in some basis of $S_k$. Because the standard basis vectors $(e_\theta)_{\theta \in \Theta \backslash \Theta_k}$ are also a basis of $S_k$, Theorem 2.34 of \cite{Axler2024} implies that the basis containing $\mu_1, \ldots, \mu_k$ has exactly $|\Theta \backslash \Theta_k|$ vectors. So, $k \leq |\Theta \backslash \Theta_k|=|\Theta|-|\Theta_k|$. Thus, the number of states yet to receive strictly positive probability is $|\Theta_k| \leq |\Theta|-k$ and, if the construction reaches $k=|\Theta|$, the bound forces $\Theta_k= \emptyset$. It follows that the construction produces an LPS with at most $|\Theta|$ beliefs.
\end{proof}

An alternative proof follows from the characterization of Pareto efficiency
in \citet[Theorem~8]{MartinezLegaz1991}. To see the connection, identify
each decision with its vector of statewise payoffs. Admissibility then
corresponds to Pareto efficiency. For the coordinatewise order, the theorem
gives a nonnegative matrix $M$ with linearly independent rows such that
the given Pareto-efficient payoff vector is lexicographically optimal under
the successive row weights. For each state $\theta$, the column $Me_\theta$
lists the weights assigned to that state. The theorem requires this column to be nonzero, so at least one row assigns positive weight to $\theta$. Normalizing each row by its sum therefore yields a full support LPS and preserves the lexicographic ranking. Since the rows are linearly independent
in $\mathbb{R}^{|\Theta|}$, the LPS contains at most $|\Theta|$ beliefs.
The proof above instead constructs the supporting beliefs directly.

\bibliography{references}
\end{document}